\documentclass[]{jfm}

\usepackage{graphicx}
\usepackage{float}
\usepackage{newtxtext}
\usepackage{newtxmath}
\usepackage{natbib}
\usepackage{hyperref}
\hypersetup{
    colorlinks = true,
    urlcolor   = blue,
    citecolor  = black,
}

\newcommand{\RomanNumeralCaps}[1]

\title{Universal aspects of wave-induced Lagrangian drift}

\author{Andrew T. Russell\aff{1}\corresp{\email{atpr@princeton.edu}},
  Michelle H. DiBenedetto\aff{1}\corresp{\email{mdiben@princeton.edu}}
 }

\affiliation{\aff{1}Department of Mechanical and Aerospace Engineering, Princeton University, Princeton, NJ 08544, USA
}

\begin{document}
\maketitle

\begin{abstract}
Travelling waves induce a mean Lagrangian drift which in general differs from the Eulerian mean flow. This occurs across numerous scales and contexts such as ocean surface waves, swimming microorganisms, and boundary layer streaming. In this study, we unify these systems via a common framework which describes general two-dimensional wavy flows. Working entirely in the Lagrangian frame, we find that the momentum and net mass transport associated with the Stokes drift (the difference between the Lagrangian and Eulerian mean flow) are universally determined by the boundary and are only non-zero when the boundary has both longitudinal and transverse motions. This result is derived entirely from incompressibility and does not depend on the Reynolds number or even constitutive relations. We then analyze the equations of motion to quantify both the Stokes and Eulerian boundary layer streaming and their effect on the total Lagrangian drift. Finally, we demonstrate that finite wave trains of arbitrary viscosity generally induce a non-local recirculating flow similar to that of surface gravity waves. However, unlike surface waves, this recirculating flow responds to both the wavelength and boundary layer scales and may be clockwise, counterclockwise, or even vanish depending on the Lagrangian drift.
\end{abstract}
\section{Introduction}
Travelling waves are ubiquitous in environmental and biological flows. Though waves often have no mean Eulerian velocity, many wavy flows include a mean Lagrangian drift which can either follow or oppose the direction of propagation. The most widely known example is perhaps the `Stokes drift' of inviscid surface gravity waves \citep{stokes1847,van2018}, however Lagrangian drift persists across the entire Reynolds number spectrum. Notably, in the Stokes flow regime, it is well-known that net displacement cannot be achieved by reciprocal motion, posing a challenge for the self-propulsion of swimming microorganisms \citep{purcell1977,lauga2009}. To circumvent this constraint, appendages known as flagella deform akin to propagating waves, effectively enabling motility through Lagrangian drift. This was originally shown by \cite{taylor1951}, who likened flagellar motion to an infinite `swimming sheet', which has since been extended to study ciliary propulsion \citep{blake1971,brennen1977} and is often used as an analog for peristaltic pumping \citep{jaffrin1971,pozrikidis1987}. At finite Reynolds numbers, an oscillating boundary layer forms where inertial phase-shifting in the velocity creates non-vanishing Reynolds stresses, generating a mean flow similar to Rayleigh streaming (\citeyear{rayleigh1884}). This boundary-induced mean flow adds complex behavior to the local Lagrangian drift, which has been analyzed in the context of streaming and mixing in the cochlea \citep{lighthill1992,li2025}, as well as in ocean free surface boundary layers \citep{longuet1953,michele2025}. While these flows are frequently related due to their similarities, namely the importance of distinguishing the Lagrangian from the Eulerian mean flow, there are also remarkable differences between them which are rarely discussed. 
\par In the case of inviscid deep water waves, the Lagrangian drift predicted by classic linear wave theory is unidirectional and yields an ostensible mean momentum and net mass transport in the direction of propagation. This apparent violation of global mass conservation arises because linear wave theory describes a wave train which is infinitely long (see \citealt{mcintyre1981}). When the waves are instead considered as a finite packet, it is shown that the momentum and net mass transport on the scale of the wavelength (local) are compensated by a recirculating flow on the scale of the wave packet (non-local) \citep{longuet1962,pizzo2025}. One might therefore expect that the swimming sheet---which also describes an infinite wave train with no net forcing---should also generate a recirculating flow when considered as a finite packet. However, this is not necessarily the case: the drift induced by the swimming sheet can have one or more stagnation points and therefore a local region of reverse flow \citep{fortune2025}. This means that a non-local recirculating flow may not always be needed to satisfy mass conservation, and that where deep-water waves become a multi-scale problem, the swimming sheet can be `contained' within the scale of the wavelength. Furthermore, the presence of stagnation points has biological implications: \cite{fortune2025} observed that the beating patterns of healthy cilia correspond to a drift profile with a different number of stagnation points than that of diseased cilia, and in the context of peristaltic flows, a region of reverse drift indicates reflux (see e.g. \citealt{fung1968}). Given that water waves and the swimming sheet reside on opposing ends of the Reynolds number spectrum, this comparison suggests that viscosity is important to the behavior of the Lagrangian drift. However, since neither flow depends on viscosity explicitly, it remains unclear what the exact role of the Reynolds number is.
\par While the previous paragraph highlighted differences in the Lagrangian drift between inviscid and viscosity-dominated waves (i.e. in the absence of a boundary layer), another puzzling comparison is that of the oscillating boundary layer. In particular, it has been known since \cite{longuet1953,longuet1960} that a stress-free surface cannot be achieved by purely irrotational water waves and hence requires a boundary layer correction (see also \citealt{weber1983}). Despite this boundary-layer flow, laboratory measurements of the recirculating flow remain well-predicted by irrotational theory \citep{van2019}. This implies that the streaming flow within a free surface boundary layer does not contribute to the momentum of water waves, which is therefore characterized entirely by the wavelength scale. Yet, in the context of cochlear streaming, \cite{lighthill1992} suggested exactly the opposite: that the momentum and net mass transport on the wavelength scale vanish, and that the recirculating flow instead compensates a non-vanishing momentum due to the boundary layer streaming. Here, the difference is that the free surface boundary layer in water waves nullifies stress, whereas the boundary layer in cochlear waves nullifies longitudinal motions at a transverse (solid) boundary, analogous to finite-inertia swimming \citep{reynolds1965,tuck1968}. It should be emphasized, however, that water waves and cochlear waves have geometrically identical boundaries in the Eulerian frame (to leading order), meaning that seemingly subtle characteristics of the boundary can lead to vastly different behaviors in the Lagrangian frame.

\par Given these contrasting behaviors in various wavy flows, the aim of the present study is to determine which parameters govern the momentum and net mass transport associated with the Lagrangian drift. More specifically, we wish to clarify its scales: under what conditions is there momentum on the scale of the wavelength, boundary layer, and wave packet? And how do these scales interact, if at all? To answer these questions, we work entirely in the Lagrangian frame, building on the analytical methods of \cite{clamond2007} and \cite{pizzo2023} previously developed for water waves. Compared to a standard Eulerian formulation, this provides a much clearer distinction between kinematics and dynamics, allowing us to separate phenomena associated with the wave motion itself from the dynamics specific to the Navier-Stokes equations. Another advantage of this approach is that the Lagrangian frame handles arbitrary boundary conditions more readily, as the Eulerian kinematic and no-slip conditions are baked into the Lagrangian frame by construction. This allows us to easily analyze the Lagrangian drift in terms of any boundary conditions we choose, including but not limited to geometric and dynamic quantities (e.g. amplitude and wall stress, respectively).

\par The remainder of this paper is as follows: in \S \ref{sec:lag}, we present the governing equations in terms of Lagrangian variables. We then apply this framework to generic wavy flows in \S\ref{sec:waves}, establishing conditions for the waves to remain permanent, as well as a universal relationship between the Lagrangian drift, kinetic energy, and vorticity first found by \cite{blaser2024}. In \S\ref{sec:mom}, we derive asymptotic relationships for the drift momentum, clarifying which parameters govern the wavelength and boundary layer scales, respectively. We then demonstrate the relationship between the local drift momentum and the non-local recirculating flow when the wave train is finite, finding that the recirculating flow can exhibit vastly different behaviors depending on the scenario. Finally, in \S\ref{sec:disc}, we discuss the implications of our findings in a variety of contexts.

\section{The Lagrangian description of motion}
\label{sec:lag}
The Eulerian reference frame is described by the velocity field $\mathbf{u}(\mathbf{x},t)$ which assigns a velocity vector to each spatial point $\mathbf{x}$ at time $t$, where boldface denotes vectors and tensors. In contrast, the Lagrangian frame is described by the fluid particle trajectories $\mathbf{x}(\mathbf{a},\tau)$ which represent the path of an individual particle labeled by a material point $\mathbf{a}$. Particle labels can refer to initial positions, however, they can also be more arbitrarily defined so long as the mapping is one-to-one and hence invertible. Here, we use $\tau$ to clarify that partial derivatives with respect to $\tau$ hold labels fixed, hereafter denoted $\dot{(\;\;)}$, while partial derivatives with respect to $t$ hold physical coordinates fixed. By definition, the particle velocity and Eulerian velocity are equivalent at the same point in space and time
\begin{equation}
    \label{lgv}
    \dot{\mathbf{x}}(\mathbf{a},\tau)=\mathbf{u}(\mathbf{x}(\mathbf{a},\tau),\tau) \iff \dot{\mathbf{x}}(\mathbf{a}(\mathbf{x},t),t)=\mathbf{u}(\mathbf{x},t).
\end{equation}
However, it should be emphasized that $\mathbf{u}(\mathbf{x}(\mathbf{a},\tau),\tau)$ and $\mathbf{u}(\mathbf{x},t)$ are functions of different independent variables and therefore have different interpretations: $\mathbf{u}(\mathbf{x}(\mathbf{a},\tau),\tau)$ describes the velocity of a specific particle at every point along its trajectory, whereas $\mathbf{u}(\mathbf{x},t)$ describes the instantaneous velocity of whichever particle occupies the point $\mathbf{x}$ at time $t$. To this end, one may view the mapping $\mathbf{x}=\mathbf{x}(\mathbf{a},\tau)$ as the family of points traced out by a single particle $\mathbf{a}$, and the inverse mapping $\mathbf{a}=\mathbf{a}(\mathbf{x},t)$ as the family of particles whose trajectories intersect a single point $\mathbf{x}$.
\par We now express the governing equations in terms of Lagrangian variables. We assume that the flow is two-dimensional such that the particle trajectories $(x,y)$ are functions of the arbitrary labelling coordinates $(a,b)$, which we specify in the following section. The Jacobian determinant of the transformation is then given by
\begin{equation}
    \label{J}
    \mathcal{J}\equiv \frac{\partial (x,y)}{\partial (a,b)}=x_a y_b - x_b y_a,
\end{equation}
where subscripts denote partial derivatives and the mapping is invertible given that $\mathcal{J}$ is sign-definite. Following \cite{pizzo2023}, the Eulerian incompressibility condition can be mapped to the Lagrangian frame as
\begin{equation}
    \label{inc}
    u_x+v_y= \frac{\partial (u,y)}{\partial (x,y)}+\frac{\partial (x,v)}{\partial (x,y)}=\mathcal{J}^{-1}\left(\frac{\partial (\dot{x},y)}{\partial (a,b)}+\frac{\partial (x,\dot{y})}{\partial (a,b)}\right)=\mathcal{J}^{-1}\dot{\mathcal{J}}=0,
\end{equation}
which states that incompressibility only requires that $\mathcal{J}$ be time-independent, though it is often convenient to choose $\mathcal{J}=1$ such that infinitesimal areas are preserved between frames (and is identically unity when the labels represent initial positions). Performing an analogous procedure, it is readily shown that the vorticity $q = v_x-u_y$ can be expressed in the Lagrangian frame as
\begin{equation}
    \label{q2}
    q\mathcal{J} = \left(\dot{x}x_b + \dot{y}y_b\right)_a-\left(\dot{x}x_a + \dot{y}y_a\right)_b.
\end{equation}
Finally, to analyze the dynamics of arbitrary Reynolds number flows, we must consider the full Navier-Stokes equations in label variables \citep{bennett2006}
\begin{subeqnarray}
    \label{ns}
    \slabel{xns}
    \mathcal{J}\ddot{x}+\left(py_b-\nu qx_b\right)_a-\left(py_a-\nu qx_a\right)_b=0, \\
    \slabel{yns}
    \mathcal{J}\ddot{y}-\left(px_b+\nu q y_b\right)_a+\left(px_a+\nu qy_a\right)_b=0.
\end{subeqnarray}
Here, $\nu$ is the kinematic viscosity, $p$ is the modified kinematic fluid pressure, and we have expressed the viscous forces in terms of vorticity for convenience. We have also written (\ref{q2}, \ref{ns}) in flux form to trivialize integration in later sections.
\section{Lagrangian description of permanent waves}
\label{sec:waves}
We now specify the wave motion in Lagrangian variables. As discussed by several authors (e.g. \citealt{clamond2007,salmon2020}), it is generally inconvenient to use initial positions as the particle labels in the context of travelling waves. Instead, we consider labels corresponding to the quiescent state of the fluid such that $(x,y)=(a,b)$ at rest, and orient the coordinate axes such that $x$ and $y$ correspond to parallel and perpendicular to the direction of wave propagation, respectively. With no loss of generality, we let these axes be Cartesian, where the labels $(a,b)$ may be referred to as `horizontal' and `vertical' for convenience (but should not be taken literally). We then take the domain to be an infinite half-space $-\infty<b\leq 0$, where $b=0$ corresponds to the wavy boundary, and impose that all wave motion vanishes in the far-field. Consequently, the Lagrangian drift at the boundary will generally be non-zero, opposite to the scenario considered by \cite{lighthill1992}; note that the two scenarios simply differ by Galilean transform.
\subsection{Particle trajectories}
For monochromatic travelling waves of permanent shape, the fluid particle trajectories take the general form
\begin{subeqnarray}
    \label{x}
    x = a + U(b)\tau + \sum_{n=1}^{\infty} x_n(b)\sin\theta_n+\chi_n(b)\cos\theta_n, \\
    y = b + Y(b) + \sum_{n=1}^{\infty} y_n(b)\cos\theta_n+\zeta_n(b)\sin\theta_n,
\end{subeqnarray}
where $U(b)$ is the mean Lagrangian drift, $k$ is the wavenumber, $c$ is the phase speed, and the wave phase $\theta_n = nk\left(a - (c-U(b))\tau\right)$ is necessarily Doppler-shifted by the drift to remove secular terms at higher orders \citep{clamond2007}. The term $Y(b)$ denotes the Lagrangian mean displacement, which arises as a kinematic constraint to maintain the incompressibility condition \eqref{inc} subject to a gauge choice $\mathcal{J}$ (see also \citealt{russell2026}). Note that incompressibility is specifically maintained by a mean stretching or squashing of the $y-$coordinate, and not $x$, otherwise the wavelength would have to change between frames. We now define a phase-average $\left<\;\;\right>=(k/2\pi)\int_{0}^{2\pi/k}(\;\;)da$ and choose $\mathcal{J}=1$ for convenience, where an expression for $Y(b)$ can then be found by substituting the trajectories \eqref{x} into \eqref{J} and phase-averaging
\begin{equation}
    \label{mwl}
    Y(b)=-\frac{1}{2}\sum_{n=1}^{\infty}nk\left(x_ny_n-\chi_n\zeta_n\right),
\end{equation}
which also ensures that the Eulerian mean boundary displacement is zero; $\left<yx_a\right>|_{b=0}=0$. 
\par We note that in the absence of a boundary layer (i.e. inviscid or Stokes flow), the trajectories \eqref{x} can often be taken as globally out-of-phase (e.g. $\chi_n=\zeta_n=0$), thereby simplifying to the approach used by \cite{clamond2007} and \cite{pizzo2023} in the context of surface waves. In our case, we have added the final terms in each expression to account for potential phase-shifting arising from finite inertia. With this added generality, we can now describe practically any permanent wave train---including those with a boundary layer---given that the decay profiles $x_n,\,y_n,\,\chi_n$ and $\zeta_n$ are arbitrary. Importantly, this will allow us to make generalizations across the entire Reynolds number spectrum.
\subsection{The permanent wave conditions}
\label{sec:perm}
We now establish conditions for the waves to remain permanent, which we define as having fixed mean momentum and energy such that the wave train does not grow nor decay. For spatially-periodic flow, we can phase-average \eqref{xns} to eliminate the horizontal flux via the fundamental theorem of calculus and integrate with respect to $b$ to find
\begin{equation}
    \label{mxns}
    \frac{\partial}{\partial \tau}\int_{-\infty}^{0}\left<\dot{x}\right>\,db = \left<py_a-\nu qx_a \right>|_{b=0},
\end{equation}
given that the wave motion vanishes in the far-field. Here, the right-hand-side of \eqref{mxns} must vanish to conserve the mean horizontal momentum, and we note that \eqref{mxns} is essentially the force balance shown in \cite{taylor1951} (his eqs. 15 and 16) but expressed in label variables. Clearly, irrotational waves $(q=0)$ are maintained by the absence of pressure forcing $(p|_{b=0}=0)$, which is often associated with a free surface (e.g. \citealt{salmon2020}). However, it is known that irrotational waves produce a non-vanishing tangential stress at the boundary, which violates the definition of a stress-free surface unless the flow is also assumed to be inviscid \citep{longuet1953,longuet1960}. This tangential stress must therefore be compensated by a boundary layer (i.e. $q\neq0$), where permanency is then maintained by some amount of pressure forcing to balance the diffusion of vorticity \citep{weber1983}, or by imposing a bottom boundary such that this diffusion is transient \citep{unluata1970}. Given that we are studying wavy flows in a broad context, we will hereafter assume that the permanent conditions are always satisfied, however the nuances surrounding these various boundaries should be recognized.
\par Next, we derive an energy integral by multiplying the momentum equations \eqref{xns} by $\dot{x}$ and \eqref{yns} by $\dot{y}$, summing them, phase-averaging, and integrating with respect to $b$ to yield
\begin{equation}
    \label{eint}
    \frac{\partial}{\partial \tau}\int_{-\infty}^{0}\left<T\right>\,db=\left<p(\dot{x}y_a-\dot{y}x_a)-\nu q(\dot{x}x_a+\dot{y}y_a)\right>|_{b=0}-\int_{-\infty}^{0}\nu\left<q^2\right>db,
\end{equation}
where $T\equiv\frac{1}{2}\left(\dot{x}^2+\dot{y}^2\right)$ is the kinetic energy density, and the last term is recognized as the viscous dissipation. Again, the right-hand-side of \eqref{eint} must vanish to conserve the mean kinetic energy. For trajectories of the form \eqref{x}, it can be shown that the particle velocities are related to the horizontal gradients via: 
\begin{equation}
    \label{derivs}
    \dot{x} = c-\left(c-U\right)x_a,\;\;\;\;
    \dot{y} = -\left(c-U\right)y_a,
\end{equation}
where it follows that $\dot{x}y_a-\dot{y}x_a=cy_a$. Substituting these relationships into \eqref{eint} and applying the horizontal force balance \eqref{mxns}, it can be verified that mean kinetic energy conservation requires
\begin{equation}
    \label{dint}
    \left<\nu q\mathbf{t}\cdot(c-U)\mathbf{t}\right>\big|_{b=0}=\int_{-\infty}^{0}\nu\left<q^2\right>db,
\end{equation}
where $\mathbf{t}=(x_a,y_a)$ is the vector tangent to a line of constant $b$, and $\mathbf{t}\cdot\mathbf{t}=x_a^2+y_a^2$ is a measure of the arc length. Here, we have intentionally expressed the left-hand-side as the product of the viscous traction with the intrinsic speed of the boundary ($c-U$) to demonstrate that the input from the boundary represents a rate of work. Hence, \eqref{dint} is the power-dissipation balance required to maintain permanent waves.
\subsection{The exact relationship between drift and vorticity}
We now present a generalization of \cite{blaser2024} to build intuition regarding the presence and direction of the Lagrangian drift. It can be verified that substituting the relationships \eqref{derivs} into the vorticity \eqref{q2} yields
\begin{equation}
    \label{q3}
    q= \left(\dot{x}x_b + \dot{y}y_b\right)_a-\left(\frac{c\dot{x} - \dot{x}^2 - \dot{y}^2}{c-U}\right)_b,
\end{equation}
where we again recognize that $\dot{x}^2+\dot{y}^2=2T$ is twice the kinetic energy density. Next, we phase-average \eqref{q3}, where the first term on the right-hand-side vanishes by periodicity and the fundamental theorem of calculus, and then integrate with respect to $b$
\begin{equation}
    \label{bal}
    U(b) =\frac{2\left<T\right>-c\mathit{\Gamma}}{c-\mathit{\Gamma}},
\end{equation}
where $\mathit{\Gamma(b)} \equiv \int_{-\infty}^{b}\left<q\right>db'$ is the circulation per unit wavelength and $\left<\dot{x}\right>= U$ by construction. Equivalently, we may also express the Lagrangian drift as an infinite sum by calculating $\left<T\right>$ directly from \eqref{x} and re-solving for $U(b)$
\begin{equation}
    \label{Usum}
    U(b)=\frac{\frac{c}{2}\sum n^2k^2\left(x_n^2+\chi_n^2+y_n^2+\zeta_n^2\right)-\mathit{\Gamma}}{1+\frac{1}{2}\sum n^2k^2\left(x_n^2+\chi_n^2+y_n^2+\zeta_n^2\right)},
\end{equation}
analogous to \cite{pizzo2023} and \cite{blaser2024}. However, we note that these studies attribute (\ref{bal}, \ref{Usum}) to vorticity conservation in two-dimensional inviscid flow. Here, we have shown that these results follow entirely from the definition of vorticity (and not the vorticity transport) in the Lagrangian frame, and are thus valid for any flow with trajectories of the form \eqref{x} regardless of viscosity and even compressibility.
\par Recognizing that all permanent travelling waves have a positive kinetic energy density ($\left<T\right>>0$), the balance \eqref{bal} has at least two important consequences. First, any wave with $c\mathit{\Gamma}\neq 2\left<T\right>$ must have a mean Lagrangian drift, where the special case of zero drift is the Gerstner wave (\citeyear{gerstner1802}). This drift occurs even when the wave locally has no oscillatory horizontal velocity (i.e. $\dot{x}=U$ at some $b$), which challenges the argument sometimes made in the surface waves literature that Lagrangian drift occurs because a particle has a greater horizontal velocity in the wave crests than in the troughs, and spends more time in the crests than the troughs (e.g. \citealt{van2018,guha2024}). These arguments necessarily invoke the oscillatory horizontal velocity, which in many contexts vanishes at the boundary altogether. Notably, microorganisms which self-propel via predominantly transverse motions (i.e. through the vertical, not the horizontal oscillations) would be unable to swim if Lagrangian drift were fundamentally attributable to these phenomena. 
\par Second, we observe that the direction of the drift is determined solely by the vorticity. From the balance \eqref{bal}, it is not immediately obvious that reverse drift should be permitted given that the kinetic energy imparted to the fluid from the boundary is a budgeted quantity. The distinction is that $\left<T\right>$ is the kinetic energy density (not the total), meaning that $c\mathit{\Gamma}$ can exceed $2\left<T\right>$ locally, and regions of reverse drift therefore represent regions where the vorticity is more concentrated than the kinetic energy. Thus, we can clarify a long-standing speculation in the peristaltic flow literature that reflux (reverse drift) is a consequence of viscosity (e.g. \citealt{shapiro1969,ibanez2021}). Here, we see that it is the vorticity which explicitly sets the reflux region, and the dependence on viscosity is implicit owing to the fact that we have not yet invoked the equations of motion.
\section{Momentum scales of permanent waves}
\label{sec:mom}
While the relationship \eqref{bal} clarifies the physical quantities responsible for the presence and direction of the Lagrangian drift, little has been revealed about its associated momentum and net mass transport. The drift momentum, which we define as $\mathcal{M}\equiv \int_{-\infty}^{0}U(b)db$, is ultimately what determines the need for a non-local recirculating flow \citep{longuet1962,mcintyre1981}, while for biological applications, a vanishing drift momentum guarantees that the Lagrangian drift has at least one stagnation point, i.e. a reflux region.
\subsection{The universal Stokes momentum}
\label{sec:stokes}
We now perform an asymptotic analysis of the particle kinematics by assuming that the decay profiles $x_n$, $y_n$, $\chi_n$, and $\zeta_n$ are at most proportional to some sufficiently small boundary amplitude $A^n$ such that the trajectories \eqref{x} converge. Though we are primarily concerned with the Lagrangian drift, let us first define the Stokes drift as the difference between the Lagrangian and Eulerian mean motions: $U_S(b)\equiv U-\left<u(\mathbf{a},\tau)\right>$, valid to second order in amplitude. By expanding the definition \eqref{lgv} and applying incompressibility \eqref{inc}, we show in Appendix \ref{sec:appa} that the Stokes drift can be expressed as
\begin{equation}
    \label{Us}
    U_S(b)= cY_b.
\end{equation}
In other words, the Stokes drift is everywhere proportional to the gradient of the mean displacement. Remarkably, \eqref{Us} follows entirely from kinematics and therefore holds for any Reynolds number, meaning that the momentum associated with the Stokes drift is universally determined by the mean displacement of the boundary
\begin{equation}
    \label{uarea}
    \int_{-\infty}^{0}U_S\,db= cY(0),
\end{equation}
given that the wave motion vanishes in the far-field (although a second boundary can be readily included). Though similar results are implicit in related surface waves literature (e.g. \citealt{longuet1969}, eq. 6), a general relationship has not before been demonstrated for generic wavy flows, including those with a boundary layer. We note that our approach in Appendix \ref{sec:appa} is similar to generalized Lagrangian mean (GLM) theory \citep{andrews1978}, but differs in that GLM uses mean trajectories as the independent variables rather than particle labels, and it is based on Eulerian (not Lagrangian) averaging. Consequently, GLM absorbs the mean displacement $Y(b)$ into the independent variables, where the relationships (\ref{Us}, \ref{uarea}) may become less clear.
\par To unpack the relationship \eqref{uarea}, we analyze the two simplest boundary conditions. First, we consider a boundary which is purely transverse, meaning that the oscillations are perpendicular to the direction of propagation
\begin{equation}
    \label{ts}
    \dot{x}(a,b=0,\tau)=U(0)\implies x_n(0)=0,\;\;\;\chi_n(0)=0,
\end{equation}
and second, a purely longitudinal boundary where the oscillations are parallel to the direction of propagation
\begin{equation}
    \label{lng}
    \dot{y}(a,b=0,\tau)=0\implies y_n(0)=0,\;\;\;\zeta_n(0)=0.
\end{equation}
In either case, we see from \eqref{mwl} that $Y(0)=0$, meaning that the boundary has no mean displacement and hence the Stokes drift has no momentum. Thus, we reach a central conclusion: the Stokes momentum is only non-zero when the boundary has both longitudinal and transverse motions, again completely independent of the Reynolds number. This result provides an \textit{a priori} explanation for the curious observation of \cite{lighthill1992}, who attributed the vanishing net Stokes drift under a transverse boundary to the magnitude of the reverse flows in the boundary layer. While it is certainly true that the Stokes drift \eqref{Us} in general includes both wavelength and boundary layer scales, here we see that a boundary layer is not strictly necessary for this cancellation, and rather Lighthill's observation is entirely due to the predominantly transverse boundary. 
\par To demonstrate this, we analyze the swimming sheet (\citealt{fortune2025}, eq. 16 adapted to our variables), which is a Stokes flow solution with no boundary layer
\begin{multline}
    \label{fl}
    U_S(b)=\frac{1}{2}ck^2e^{2kb}\big[(A_l^2-A_t^2-2A_lA_t\cos\phi)\\+4kb(A_l^2+A_lA_t\cos\phi)+2k^2b^2(A_l^2+A_t^2+2A_lA_t\cos\phi)\big].
\end{multline}
Here, $A_l$ and $A_t$ are longitudinal and transverse amplitudes respectively, and $\phi$ is a relative phase lag between the longitudinal and transverse motions such that $\phi=0$ corresponds to perfectly out-of-phase. Note that in the absence of a boundary layer, there is no Eulerian streaming flow and the difference between Lagrangian and Stokes becomes unimportant (i.e. $U_S=U$). Integrating \eqref{fl}, we see that
\begin{equation}
    \label{flarea}
    \int_{-\infty}^{0}U_S(b)db=-\frac{1}{2}ckA_lA_t\cos\phi,
\end{equation}
which clearly shows that the Stokes momentum is zero for either $A_l=0$ or $A_t=0$, or when the boundary motions are in-phase; $\phi=\pi/2$. In any of these cases, the Stokes drift always has at least one stagnation point and therefore a guaranteed reflux region, as has been recently observed in the peristaltic flow literature (\citealt{trevino2025}, fig. 8). Additionally, it can be seen that setting $A_l=-A_t$ and $\phi=0$ recovers the classic drift momentum for irrotational surface waves (\citealt{van2018}, eq. 2.5) despite that \eqref{flarea} was obtained from a Stokes flow solution, again demonstrating the universality of the Stokes momentum (shown explicitly in Appendix \ref{sec:appc}). Finally, we emphasize that the relationships (\ref{Us}, \ref{uarea}) apply to any two-dimensional, incompressible, permanent waves of small amplitude, independent of any constitutive or dispersion relations. Hence, our results also apply to swimming and peristalsis in non-Newtonian fluids (e.g. \citealt{lauga2007,bohme1983}).
\subsection{The streaming momentum}
\label{sec:stream}
The previous section demonstrates a universal kinematic relationship for the Stokes drift and therefore the Lagrangian drift in limiting cases where there is no boundary layer. Once a boundary layer is present, we must seek a dynamic description by invoking the equations of motion. Given that we have only assumed an ansatz for the trajectories, it will be convenient to eliminate the pressure from \eqref{ns}. This can be achieved by manipulating \eqref{ns} to write the vorticity transport equation in Lagrangian variables
\begin{multline}
\label{qdot}
\dot{q}-\nu\left[(x_b^2+y_b^2)q_a-(x_ax_b+y_ay_b)q_b\right]_a\\+\nu\left[(x_ax_b+y_ay_b)q_a-(x_a^2+y_a^2)q_b\right]_b=0.
\end{multline}
Here, we recognize that the phase-averaged vorticity $\left<q\right>$ is time-independent due to the symmetric role of $a$ and $\tau$ per the trajectories \eqref{x}. Thus, phase-averaging \eqref{qdot} yields
\begin{equation}
\label{q}
\nu\left<(x_ax_b+y_ay_b)q_a-(x_a^2+y_a^2)q_b\right>_b=0,
\end{equation}
where the $a-$flux has vanished by periodicity and the fundamental theorem of calculus. Physically, \eqref{q} states that there is no net diffusion of vorticity through pathlines, i.e. that the vorticity is bounded for permanent waves. 
\par We now asymptotically solve (\ref{qdot}, \ref{q}) to recover the total Lagrangian drift. For ease of presentation, the details are provided in Appendix \ref{sec:appb}, where we find that the leading order drift can be expressed as
\begin{equation}
    \label{U2}
    U(b)= cY_b+\nu^{-1}\int_{-\infty}^{b}\left<\dot{x}\dot{y}\right>db'.
\end{equation}
Thus, contrasting this dynamic result with our previous kinematic result \eqref{Us}, it becomes clear that the Eulerian streaming flow is given by the integrated Reynolds shear stress
\begin{equation}
    \label{Ue}
    \left<u(\mathbf{a},\tau)\right>=\nu^{-1}\int_{-\infty}^{b}\left<\dot{x}\dot{y}\right>db',
\end{equation}
analogous to \cite{lighthill1992}. As expected, \eqref{Ue} is strictly a boundary layer flow, vanishing in the Stokes flow limit ($\nu\rightarrow\infty$) or when the horizontal and vertical oscillations are perfectly out-of-phase, i.e. irrotational. In contrast, the Stokes drift is composed of both wavelength and boundary layer scales (to be shown below), though we have not assumed anything about the boundary layer thickness. Finally, we note that the decay profiles specifying $\dot{x}$ and $\dot{y}$ are not necessarily known at this point and are needed to compute the drift momentum, unlike the Stokes momentum \eqref{uarea} which is specified entirely by boundary conditions.
\par To obtain the decay profiles and resulting drift momentum, we show in Appendix \ref{sec:appc} that linearizing the vorticity transport \eqref{qdot} reduces to an ordinary differential equation whose solution completely describes the linear motion. This yields an explicit expression for the Lagrangian drift, which to lowest order is given entirely by products of first-order quantities. Following the results of \S \ref{sec:stokes}, we again consider the case of both a purely transverse and purely longitudinal boundary, where the total drift momentum for each is given by
\begin{subeqnarray}
    \label{mtl}
    \slabel{mtlt}
    \text{transverse:}\;\;\mathcal{M}=\frac{1}{2}ckA_t^2\left(1-\frac{1}{4r}-\frac{3}{4r^2}\right), \\
    \slabel{mtll}
    \text{longitudinal:}\;\;\mathcal{M}=\frac{3}{8}ckA_l^2\left(\frac{1}{r}-\frac{1}{r^2}\right).
\end{subeqnarray}
Here, $R\equiv c/k\nu$ is the Reynolds number and $r=\sqrt{(\sqrt{1+R^2}+1)/2}$ is effectively the ratio of the wavelength scale $(1/k)$ to the boundary layer scale $(1/kr)$, which simplifies to the familiar thin boundary layer scaling $1/r \sim \sqrt{2/R}$ for $R\gg1$. As we saw from \eqref{flarea}, the Stokes momentum for a purely transverse or longitudinal boundary is always zero and thus \eqref{mtl} appears to be purely Eulerian, vanishing in the Stokes flow limit as $r\to1$. Since the Eulerian streaming is strictly a boundary layer flow, this would suggest that the drift momentum \eqref{mtl} resides entirely in the boundary layer, as in \cite{lighthill1992}. However, we argue that this interpretation can be qualitatively misleading despite that \eqref{mtl} is quantitatively correct.

\begin{figure}
  \centerline{\includegraphics[width=\textwidth]{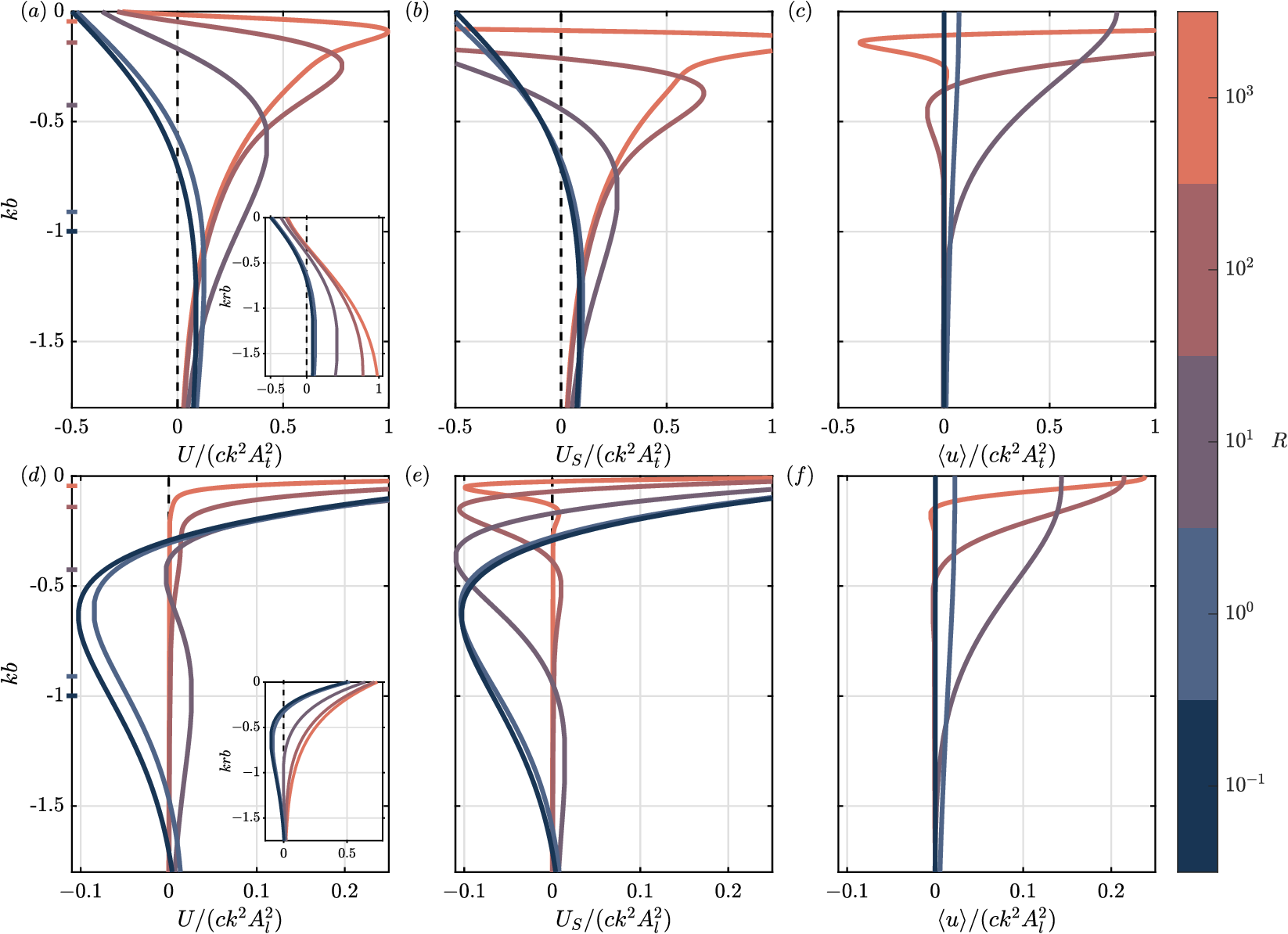}}
  \caption{Mean Lagrangian, Stokes, and Eulerian velocity profiles for (top) a purely transverse boundary, and (bottom) a purely longitudinal boundary. The dashed line denotes $U=0$ to distinguish regions of reverse flow, and the colored ticks denote $kb=-1/r$ to illustrate the relative boundary layer thickness. The insets are identical to their parent figure but the vertical axis is instead normalized by the boundary layer scale.}
\label{fig:tlp}
\end{figure}
\par Before substantiating this claim, we first plot the Lagrangian, Stokes, and Eulerian mean velocities for both a transverse and longitudinal boundary at various Reynolds numbers in figure \ref{fig:tlp} (taken from \eqref{UU} and \S\ref{sec:shape}). For reference, each viscous scale is marked on the vertical axis of figure \ref{fig:tlp}(a,d). Here, we see from figure \ref{fig:tlp}(d) that the longitudinal Lagrangian drift decays within the viscous scale $1/kr$, as best seen from the inset, and does not vary on the wavelength scale $1/k$ except in the Stokes flow limit where $r\to1$. In contrast, we see from figure \ref{fig:tlp}(a) that the transverse Lagrangian drift always varies across both the viscous and wavelength scales. Since the Eulerian streaming (fig. \ref{fig:tlp}c,f) is strictly a boundary layer flow, this difference can only arise through the Stokes drift (fig. \ref{fig:tlp}b,e), which is single-scaled for a longitudinal boundary but multi-scaled for a transverse boundary. We also see that the Stokes drift in each case has a universal shape related to the fact that its momentum (i.e. enclosed area) must always be zero by \eqref{flarea}. Consequently, the surface Stokes drift $U_S(0)$ is finite for the longitudinal case but diverges for the transverse case, as the area enclosed by the reverse flow must remain fixed while being squished into an increasingly thin region. This apparent blowup is regularized by the surface Eulerian streaming $\left<u\right>(0)$ such that the total Lagrangian drift remains finite at the boundary, as is known in the cochlear streaming literature \citep{lighthill1992,edom2014}.
\par We now return to the interpretation of \eqref{mtl}. We have observed that the longitudinal Lagrangian drift (fig. \ref{fig:tlp}d) has zero momentum for $r\to 1$ and otherwise varies only on the viscous scale $1/kr$. In this case, we can corroborate the earlier conclusion that the drift momentum \eqref{mtll} resides entirely in the boundary layer. This conclusion also applies to the transverse case at small Reynolds numbers (fig. \ref{fig:tlp}a) where the streaming may be viewed as a finite-inertia correction to \eqref{fl} (which has no momentum for $A_l=0$). However, as the Reynolds number increases, we see from figure \ref{fig:tlp}(b) that the transverse Stokes drift becomes increasingly scale-separated $(r\gg1)$ until the wavelength and boundary layer scales barely overlap.  In this case, it becomes inappropriate to interpret the two distinct scales of the Stokes drift as interacting (whereas \eqref{flarea}, while quantitatively correct, does not distinguish between them), and we instead see from figure \ref{fig:tlp}(a,b,c) that the prominent interaction is between the Eulerian and Stokes streaming (i.e. the Stokes drift in the boundary layer).

\par To better describe this interaction, we emphasize that expressing the drift momentum in terms of geometric quantities $(A_t,A_l,\phi)$ is merely a choice which is often convenient for interpretation. One shortcoming of this choice is that geometric boundary conditions (because they are not related to dynamics) do not uniquely govern the wavelength or viscous scales; they can only set the total Stokes momentum through \eqref{flarea}. 
Once there is clear scale separation ($r\gg1$), it is preferable to choose a dynamic parameter which only appears in the streaming terms by construction. To this end, we replace the real values $(A_l,\phi)$ with a complex-valued wall stress $\mathcal{T}_w$ corresponding to the amplitude of the linear tangential stress at the boundary. Note that the boundary is now completely general and may have both longitudinal and transverse motions. Under this reformulation, $A_l$ and $\phi$ are now encoded in a combination of $\mathcal{T}_w$ and $A_t$ (see \S\ref{sec:wall}), and the total drift momentum (assuming $r\gg1$) is given by
\begin{multline}
    \label{Mstress}
   \mathcal{M}=\underbrace{\frac{1}{2}ckA_t^2-\mathcal{S}}_{\text{Stokes}}+\underbrace{\mathcal{S}+\frac{A_t}{c}\text{Im}\left(\mathcal{T}_w\right)+\frac{3r}{4c^3k}|\mathcal{T}_w|^2}_{\text{Eulerian}}\\=\frac{1}{2}ckA_t^2+\frac{A_t}{c}\text{Im}\left(\mathcal{T}_w\right)+\frac{3r}{4c^3k}|\mathcal{T}_w|^2,
\end{multline}
where $\mathcal{S}$ represents the net Stokes streaming (reported in \ref{Usu2}). We can now see that \eqref{Mstress} provides a much clearer interpretation of the drift momentum despite that \eqref{Mstress} and \eqref{mtl} are equivalent under the same conditions. Specifically, \eqref{Mstress} shows that the net Stokes streaming is always cancelled by part of the net Eulerian streaming whenever there is scale separation, as suggested by figure \ref{fig:tlp}(b,c). The remaining Stokes term is simply the Stokes momentum \eqref{flarea} for irrotational waves (a wavelength-scale term) following from the fact that the vorticity is confined to a thin boundary layer for large $R$. We may then conclude that the first term in \eqref{mtlt} is associated with the wavelength-scale Stokes drift (for $r\gg1$), not the boundary layer-scale Eulerian streaming as might have been expected following \eqref{flarea}. 
\par Finally, \eqref{Mstress} also reveals that the total (i.e. Lagrangian) streaming momentum for scale-separated waves may be primarily quantified by the wall stress. Hence, the special case where the boundary layer has no momentum is a free surface $(\mathcal{T}_w=0)$, consistent with \cite{weber1983} and \cite{michele2025} (their eqs. 5.2 and 3.38, respectively), though they did not analyze the drift momentum directly. It follows that the drift momentum---and therefore the recirculating flow---under deep-water waves is identical to that predicted by irrotational theory, in agreement with \cite{van2019}, despite the fact that purely irrotational waves do not satisfy the stress-free boundary condition. We remark, however, that streaming cannot be neglected in regard to the recirculating flow in general, as we shall now investigate.

\subsection{The recirculating flow}
\label{sec:re}
Lastly, we demonstrate the onset of the non-local recirculating flow. First, we briefly re-consider the trajectories \eqref{x} as a displacement from the rest position: $x=a+\xi(a,b,\tau)$, $y=b+\eta(a,b,\tau)$. It follows that the incompressibility condition \eqref{inc} can be written as
\begin{equation}
    \label{jdot}
    \dot{\mathcal{J}}=\dot{x}_a+\dot{y}_b+\left(\xi_a\eta_b-\xi_b\eta_a\right)_\tau=0,
\end{equation}
and the vorticity \eqref{q2} as
\begin{equation}
    \label{q4}
    q=\dot{y}_a-\dot{x}_b+\left(\dot{\xi}\xi_b+\dot{\eta}\eta_b\right)_a-\left(\dot{\xi}\xi_a+\dot{\eta}\eta_a\right)_b.
\end{equation}
Here, we see that the first two terms in \eqref{jdot} and \eqref{q4} take the form of a divergence and curl, respectively. However, in contrast to the Eulerian frame, incompressible and irrotational flow do not respectively correspond to a divergence-free and curl-free velocity with respect to the labels. Now, matching $\xi$ and $\eta$ to the displacements given in \eqref{x}, it can be verified from \eqref{mwl} that $\left<\xi_a\eta_b-\xi_b\eta_a\right>=-Y_b$, and from \eqref{bal} that $\left<q\right>+\left<\dot{\xi}\xi_a+\dot{\eta}\eta_a\right>_b=-U_b$. Hence, phase-averaging \eqref{jdot} and \eqref{q4} yields
\begin{subeqnarray}
    \slabel{div}
\left<\dot{x}\right>_a+\left<\dot{y}\right>_b=0, \\
    \slabel{crl}
    \left<\dot{y}\right>_a-\left<\dot{x}\right>_b=-U_b.
\end{subeqnarray}
It is now convenient to define a stream function for the total mean flow $\psi_a=-\left<\dot{y}\right>$ and $\psi_b=\left<\dot{x}\right>$ such that \eqref{div} is always satisfied, and \eqref{crl} becomes a linear Poisson equation
\begin{equation}
    \label{ps}
    \psi_{aa}+\psi_{bb}=U_b.
\end{equation}
Immediately, we see that a solution to \eqref{ps} is simply the integrated Lagrangian drift
\begin{equation}
    \label{psil}
    \psi(b)=\int_{-\infty}^{b}U\,db',
\end{equation}
whose boundary value is equivalent to the drift momentum $\mathcal{M}$. Given that there can be no mass flux through the boundary, $\psi(b=0)$ must remain constant for all $a$ such that the boundary is a streamline. This condition is only satisfied when the wave train is truly infinite, and is immediately violated once the wave train has finite length, even if this length may be effectively infinite relative to the wavelength. For example, if a quiescent region exists some distance away from the wave train where $\psi(b=0)=0$, then we must also have $\psi(b=0)=0$ within the wave train. In which case, there must exist an additional compensating flow, and the wave train as a whole must have zero total momentum \citep{mcintyre1981}.
\par To derive this compensating flow, we now consider that the wave train has finite length $L$. Physically, this could represent e.g. the length of a water wave packet or ciliary array, and $k$ now represents a characteristic wavenumber. We then assume that this length is arbitrarily long compared to the characteristic wavelength $(kL\gg 1)$, and define the slow variables $(\mathcal{A},\mathcal{B},\mathcal{T})\equiv (1/kL)(a,b,\tau)$ similar to \cite{van2016}. The wave amplitude therefore becomes a slowly-varying envelope $A\to A(\mathcal{A},\mathcal{T})$, introducing envelope-scale corrections to the Lagrangian drift and its associated momentum \citep{blaser2026}. However, because the momentum of the recirculating flow must balance that of the Lagrangian drift to leading order (i.e. that of the wavelength and boundary layer scales), we can take the infinite description of the Lagrangian drift to be locally valid for sufficiently long $L$ \citep{salmon2020}. Thus, splitting the stream function into a drift component and recirculating component $\psi=\psi^D+\psi^R$, we see that the drift component corresponds to the particular solution of \eqref{ps}, given by \eqref{psil}, and the recirculating component corresponds to the homogeneous solution governed by
\begin{equation}
    \label{laplace} \psi^R_{\mathcal{A}\mathcal{A}}+\psi^R_{\mathcal{B}\mathcal{B}}=0,\;\;\;\psi^R(\mathcal{A},0,\mathcal{T})=-\mathcal{M}(\mathcal{A},\mathcal{T}).
\end{equation}
Here, the drift momentum $\mathcal{M}$ is the same as we found previously (to leading order), but now depends on the slow variables implicitly through the wave amplitude. Consequently, the recirculating flow $\psi^R$ depends only on the slow variables, and \eqref{laplace} admits the following half-space solution
\begin{equation}
    \label{psir}
    \psi^R=\frac{1}{\pi}\int_{-\infty}^{\infty}\frac{\mathcal{M}(\mathcal{A'},\mathcal{T})\mathcal{B}}{\left(\mathcal{A}'-\mathcal{A}\right)^2+\mathcal{B}^2}d\mathcal{A}',
\end{equation}
via the theory of Poisson kernels \citep{pizzo2025,blaser2026}. From \eqref{psir}, we see that the recirculating flow decays algebraically with respect to the slow variables rather than exponentially as in the Lagrangian drift, and is thus non-zero at distances where the Lagrangian drift has decayed entirely (see also \citealt{van2015}). Furthermore, the Poisson equation \eqref{ps} governing the total mean flow is just the definition of vorticity simplified for trajectories of the form \eqref{x} and is not itself a dynamic equation. Hence, the general form of the recirculating flow is universal for any incompressible (finite) wave train of small amplitude. All dynamics and assumptions therein are encoded in the drift momentum, and the only additional assumption we have made is that the wave train is slowly-varying.
\par
\begin{figure}
  \centerline{\includegraphics[width=\textwidth]{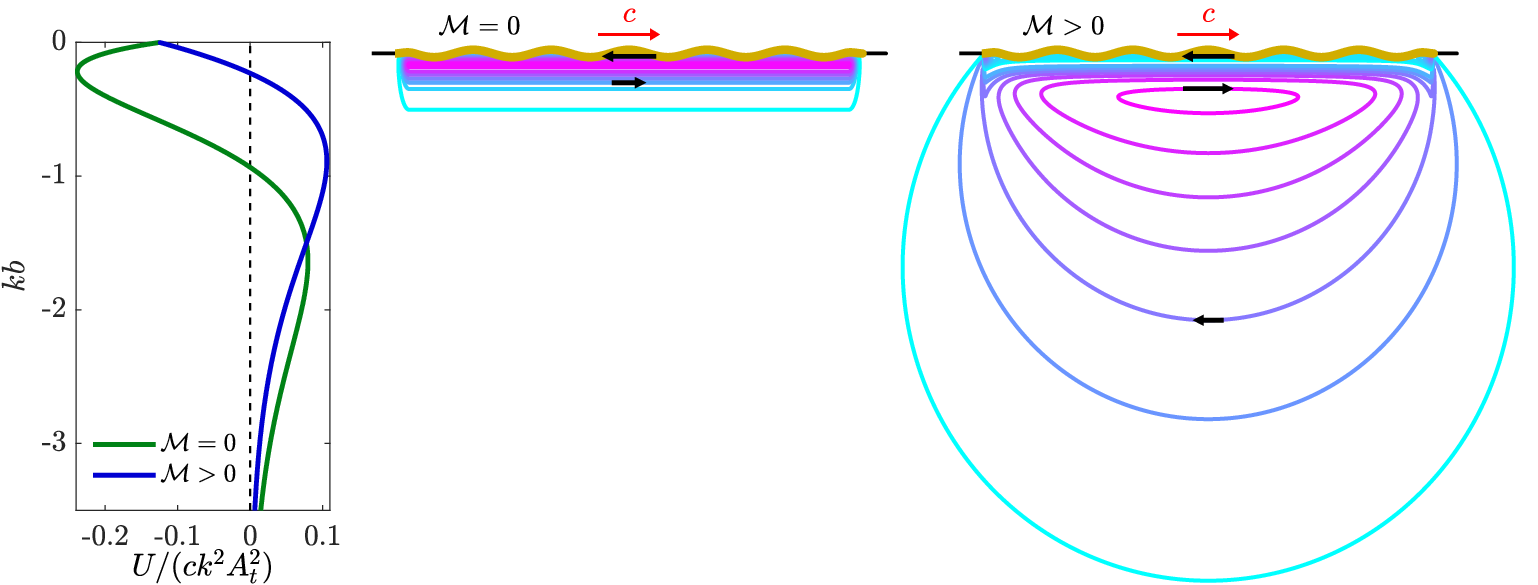}}
  \caption{Two swimming sheets with and without a recirculating flow where the amplitudes are uniform everywhere except near the edges. Both have identical wavelength, phase speed, and transverse amplitude. The non-recirculating case has $A_l=\sqrt{3}A_t/2$ and $\phi=\pi/2$, while the recirculating case has $A_l=(1-\sqrt{7}/2)A_t$ and $\phi=0$. Both drift profiles are computed from \eqref{fl} and each have $U(0)=-ck^2A_t^2/8$. The streamlines are generated from the sum of (\ref{psil}, \ref{psir}), and each wave train has a total length of $L=12\pi/k$. The colorbar represents streamline values with pink being larger than blue in magnitude, while the black arrows represent the mean velocity.}
\label{fig:packets}
\end{figure}

  We can now demonstrate that the recirculating flow may exhibit strikingly different behaviors depending on the context. As is well-known, irrotational waves have a strictly positive drift momentum (via \ref{bal}) and therefore a recirculating flow which is always clockwise for right-propagating waves (e.g. \citealt{longuet1962,pizzo2025}). However, we saw in \S \ref{sec:stokes} that the drift momentum in other contexts is not always non-zero, nor is it always sign-definite. Notably, in the Stokes flow regime, it follows from \eqref{flarea} and \eqref{psir} that a purely transverse or longitudinal boundary does not have a recirculating flow, and that all motion remains within $b\sim1/k$ despite introducing a new length scale $L$. Alternatively, the drift momentum may also be negative, in which case the recirculating flow is counterclockwise. Perhaps one of the most interesting consequences is that it is possible to have two swimming sheets with identical wavelength, phase speed, and swimming speed $U(0)$, but achieve their swimming speed via different boundary geometries such that one has a recirculating flow while the other does not. We present an example of this in figure \ref{fig:packets}, which also illustrates the scale of the recirculating flow relative to the Lagrangian drift. 

\par Finally, for arbitrary Reynolds numbers, we emphasize that \eqref{psir} does not distinguish between local scales and may be `activated' by the wavelength and/or boundary layer scale. An example of a recirculating flow induced entirely by streaming is a purely longitudinal boundary at moderate Reynolds number, as seen in figure \ref{fig:tlp}(d). Note that the streaming under a finite wave train is justifiably quasi-steady because the viscous timescale $\tau_\nu \sim 1/(k^2r^2\nu)$ is always fast relative to the passage of the wave train $\tau_p\sim L/c$ since the diffusion of vorticity is bounded for permanent waves. If the wave train is not permanent, streaming may still be treated as quasi-steady but only at high Reynolds numbers where the boundary layer thickness is approximately constant over times of $\mathcal{O}(\tau_p)$ \citep{harrison1908,longuet1960}. This is the case for mechanically-generated surface wave packets (e.g. \citealt{van2019}) since there is no pressure forcing to balance the diffusion of vorticity from the free surface boundary layer in \eqref{mxns}. In these types of experiments, vorticity still reaches its would-be steady-state depth of $b\sim1/kr$ rather quickly (since $r\gg1$), but takes considerable time to diffuse much further (see also \S\ref{sec:wall}). Hence, the Lagrangian drift due to a passing surface wave packet is nearly irrotational because the boundary layer is thin, and the recirculating flow is unaffected because free surface boundary layers do not contribute to the drift momentum.
 \section{Discussion and conclusions}
 \label{sec:disc}
In this study, we have shown that wave-induced Lagrangian drift, despite existing across an array of different scales and contexts, has some universal properties. First, for any permanent, two-dimensional, incompressible waves of small amplitude, we found in \S\ref{sec:stokes} that the momentum and net mass transport associated with the Stokes drift are determined entirely by the Lagrangian mean displacement of the boundary, and are only non-zero when the boundary has both longitudinal and transverse motions. This result was obtained without invoking the equations of motion and therefore holds for any Reynolds number, as well as for non-Newtonian fluids (note, only the integrated Stokes drift is universal; the pointwise Stokes drift \eqref{Us} is generally unknown without dynamics). In the absence of boundary layer streaming, the Stokes and Lagrangian drifts are equivalent and thus our analysis provides a simple explanation for why a purely transverse or longitudinal swimming sheet does not yield a net mass transport, in stark contrast to inviscid surface waves. 
\par Next, we investigated the influence of boundary layer streaming in \S\ref{sec:stream}. We found that the drift momentum under a longitudinal boundary resides entirely in the boundary layer for any finite Reynolds number, whereas the drift momentum under a transverse boundary resides in the boundary layer for small Reynolds numbers but mostly in the wavelength-scale for large Reynolds numbers. For scale-separated waves ($R\gg1$), we found that the net Stokes streaming is always cancelled by part of the net Eulerian streaming for any wavy boundary, and that the remaining streaming momentum may be largely quantified by the wall stress. Thus, the special case where the total streaming momentum vanishes is a free surface, where the drift momentum is then equivalent to that predicted by irrotational theory. Finally, we found in \S\ref{sec:re} that the local Lagrangian drift of an isolated finite wave train generally induces a non-local recirculating flow which is universal in both the integrated and pointwise sense. This recirculating flow responds to both the wavelength and boundary layer scales and may be clockwise, counterclockwise, or even vanish depending on the drift momentum.
\par While this study builds on analytical methods previously developed for surface waves \citep{clamond2007,pizzo2023}, some of the most interesting implications are for waves within the Stokes flow regime. Notably, equations \eqref{flarea} and \eqref{psir} demonstrate that waving microorganisms could - in principle - control the presence and direction of the recirculating flow by manipulating their beating pattern (boundary geometry). For example, it may benefit organisms with a distinct head and tail (e.g. spermatozoa, as in \citealt{lauga2007}) for the recirculating flow to converge at one end of the wave train and away from the other for nutrient transport and/or waste expulsion; a similar trend was observed by \cite{hansen2021}. Furthermore, the sign of the drift momentum (i.e. the direction of the recirculating flow) may change without changing the swimming direction, though this will generally change the swimming speed. In this regard, we also point out that \cite{fortune2025} observed that the beating patterns of healthy cilia corresponded to drift profiles without stagnation points (guaranteed recirculating flow), while unhealthy cilia corresponded to drift profiles with stagnation points (weaker or no recirculating flow).
 \par Though our analysis has considered waves which vanish in the far-field, it can be seen that \eqref{uarea} simply becomes a difference between the top and bottom boundaries in the case of channel flow, which therefore has implications for peristalsis. In particular, the net pumping due to the Stokes drift is universally determined by the boundaries, and it does not contribute to the total Lagrangian pumping for any two transverse, longitudinal, or flat boundaries (via eqs. \ref{uarea}, \ref{ts}, \ref{lng}). This likely explains the large reflux regions observed in \cite{ibanez2021} and \cite{trevino2025}, though we note that the Eulerian mean flow is more complicated than just boundary layer streaming in the case of channel flow (e.g. \citealt{edom2014,li2025}). Thus, \eqref{uarea} may be useful to consider in the design of engineered flows to minimize reflux and optimize pumping. Note that peristaltic flows are typically modelled in the infinite description and it is assumed that any net fluid outflow is replenished externally (as opposed to by a recirculating flow like we saw for an isolated finite wave train). 
\par Finally, given that we have only needed to invoke the equations of motion to describe the effects of boundary layer streaming (which is not always present), it is natural to raise the question of where dynamics actually enter the problem. To this end, we remark that the dynamic influence has been largely hidden in the assumptions of small and slowly-varying amplitude, as \eqref{flarea} and \eqref{psir} are asymptotically correct for any $A(\mathcal{A},\mathcal{T})$ satisfying these criteria. This could include e.g. a surface wave packet of several superimposed frequencies, or a monochromatic wave of finite length as seen in figure \ref{fig:packets}. Consequently, the relationships shown in this paper are only universal to leading order with the exception of \eqref{bal} when the waves are infinite. If we were to continue our analysis to higher orders, incompressibility alone would no longer be sufficient to close the drift momentum. Nonetheless, the small amplitude assumption is employed in nearly all of the literature cited in the present study, and thus our results remain widely applicable.

 \backsection[Acknowledgements]{A.T.R. thanks A. Blaser and L.R. Seitz for fun discussions which contributed towards motivating the present study.} 

\backsection[Funding]{This work was supported by the National Science Foundation, Grant No. 2537068. This material is based upon work supported by the Air Force Office of Scientific Research under award number FA9550-23-F-0014 in the amount \$139400.}


\backsection[Declaration of interests]{The authors report no conflict of interest.}


\backsection[Author ORCIDs]{A.T. Russell, https://orcid.org/0009-0004-5026-8555; M.H. DiBenedetto, https://orcid.org/0000-0003-2657-1971.}

 \appendix
 \section{Kinematic asymptotics}
\label{sec:appa}
 Upon employing the small amplitude assumption, it can be seen from \eqref{x} that $\mathbf{x}=\mathbf{a}$ to zeroth order, and therefore $\mathbf{u}(\mathbf{a},\tau)=\dot{\mathbf{x}}(\mathbf{a},\tau)$ to linear order. We can then expand the particle trajectories, velocity field, and Jacobian as
\[ \mathbf{x}=\mathbf{a}+\mathbf{x}^{(1)}+...,\;\;\;\;\mathbf{u}=\mathbf{u}^{(1)}+\mathbf{u}^{(2)}+...,\;\;\;\;\mathcal{J}=1+\mathcal{J}^{(1)}+...,
\]
where parenthesized superscripts denote the relative magnitude of each term in powers of $A$. We then Taylor expand the definition \eqref{lgv} to obtain the following relationship
\begin{equation}
    \label{exp2}
    \dot{x}(\mathbf{a},\tau)=u(\mathbf{x}(\mathbf{a},\tau),\tau)=\dot{x}^{(1)}+x^{(1)}\dot{x}^{(1)}_a+y^{(1)}\dot{x}^{(1)}_b+u^{(2)}(\mathbf{a},\tau)+...
\end{equation}
where we have used $u^{(1)}(\mathbf{a},\tau)=\dot{x}^{(1)}$. We can now phase-average \eqref{exp2}, where we recover an expression for the Lagrangian drift
\begin{equation}
    \label{aU}
    U(b)=\left<x^{(1)}\dot{x}^{(1)}_a+y^{(1)}\dot{x}^{(1)}_b\right> + \left<u^{(2)}(\mathbf{a},\tau)\right>+...
\end{equation}
Here, we recognize that $u^{(2)}(\mathbf{a},\tau)=u^{(2)}(\mathbf{x},t)$ to leading order, and hence $\left<u^{(2)}(\mathbf{a},\tau)\right>$ is equivalent to the lowest order Eulerian mean flow. However, it should be emphasized that the Lagrangian and Eulerian mean velocities are functions of different independent variables and different averaging definitions, meaning that defining the Stokes drift as their difference is only justified asymptotically under the assumption of small amplitude. We now consider the incompressibility condition \eqref{inc} by calculating the Jacobian to linear order
\begin{equation}
    \label{lJa}
    \mathcal{J}^{(1)}=x_a^{(1)}+y_b^{(1)}=(y_1'+kx_1)\cos\theta_1+(\zeta_1'-k\chi_1)\sin\theta_1,
\end{equation}
where primes are used here to denote derivatives with respect to $b$. Thus, the Jacobian is time-independent for $y_1'=-kx_1$ and $\zeta_1'=k\chi_1$. Substituting these into \eqref{aU}, we find that
\[
    U(b)=\frac{ck}{2}\left(\chi_1\zeta_1'- x_1y_1'+\chi_1'\zeta_1 - x_1'y_1\right) + \left<u^{(2)}(\mathbf{a},\tau)\right>+...
\]
where the first term can be recognized as the gradient of the mean displacement \eqref{mwl} to leading order. Subtracting $\left<u^{(2)}(\mathbf{a},\tau)\right>$ from both sides and truncating the expansion, we obtain \eqref{Us}. Note that the same analysis can be used to show that $\left<v^{(2)}(\mathbf{a},\tau)\right>=0$.
 \section{Dynamic asymptotics}
 \label{sec:appb}
To obtain an asymptotic expression for the Lagrangian drift, we expand the vorticity as $q=q^{(1)}+q^{(2)}+...$, where the vorticity at linear order is readily found from \eqref{q2} and \eqref{x}:
\begin{equation}
    \label{lq}
    q^{(1)}=\dot{y}^{(1)}_a-\dot{x}^{(1)}_b=ck(x_1'+ky_1)\cos\theta_1-ck(\chi_1'-k\zeta_1)\sin\theta_1,
\end{equation}
By incompressibility \eqref{lJa}, the linear vorticity \eqref{lq} then becomes:
\begin{equation}
    \label{qone}
    q^{(1)}=c\underbrace{(k^2y_1-y_1'')}_{q_1}\cos\theta_1+c\underbrace{(k^2\zeta_1-\zeta_1'')}_{\omega_1}\sin\theta_1.
\end{equation}
We now consider the vorticity equation \eqref{qdot} at linear order:
\begin{equation}
    \label{lqt}
    \dot{q}^{(1)}\nu^{-1}-q^{(1)}_{aa}-q^{(1)}_{bb}=0.
\end{equation}
Substituting \eqref{qone} into \eqref{lqt}, we obtain the following equations
\begin{subeqnarray}
    \label{rels}
    k^2\omega_1 = \omega_1'' -\nu^{-1}kcq_1, \\ k^2q_1= q_1'' +\nu^{-1}kc\omega_1.
\end{subeqnarray}
Now, we apply our asymptotic expansions to the phase-averaged vorticity equation \eqref{q}, where it is found that the mean vorticity at second order must satisfy
\begin{equation}
    \label{mq}
    \left<q^{(2)}_b\right>=\left<\left(x_b^{(1)}+y_a^{(1)}\right)q^{(1)}_a-2x_a^{(1)}q^{(1)}_b\right>,
\end{equation}
From \eqref{rels}, equation \eqref{mq} can be reduced to
\begin{equation}
    \label{mq2}
    \left<q^{(2)}_b\right>=\frac{c}{2}\left[(q_1y_1)''+(\omega_1\zeta_1)''+ck\nu^{-1}(y_1\omega_1-\zeta_1q_1)\right],
\end{equation}
which can be twice integrated to recover the circulation
\begin{equation}
    \label{mc}
    \mathit{\Gamma}^{(2)}=\frac{c}{2}\left(q_1y_1+\omega_1\zeta_1+ck\nu^{-1}\int_{-\infty}^{b}\zeta_1y_1'-y_1\zeta_1'db'\right).
\end{equation}
We now use \eqref{Usum} to compute the leading order Lagrangian drift, additionally re-substituting the definitions of $q_1$ and $\omega_1$
\begin{equation}
    \label{b9}
    U^{(2)}=\frac{c}{2}\left[(y_1y_1')'+(\zeta_1\zeta_1')'-ck\nu^{-1}\int_{-\infty}^{b}\zeta_1y_1'-y_1\zeta_1'db'\right].
\end{equation}
Finally, re-substituting $y_1'=-kx_1$ and $\zeta_1'=k\chi_1$ for the derivatives in \eqref{b9}, the first two terms can be recognized as the gradient of the leading order mean displacement \eqref{mwl}, and the integrand can be recognized as the Reynolds shear stress $\nu^{-1}\left<\dot{x}^{(1)}\dot{y}^{(1)}\right>$. Hence, the drift can be rewritten as
\begin{equation}
    \label{b10}
    U^{(2)}=cY_b^{(2)}+\nu^{-1}\int_{-\infty}^{b}\left<\dot{x}^{(1)}\dot{y}^{(1)}\right>db'.
\end{equation}
as given in \eqref{U2}, where we have dropped the parenthesized superscripts to reduce clutter. Note that there are several ways to arrive at \eqref{b10}, many of which do not require directly substituting the trajectories \eqref{x} into the vorticity equation \eqref{qdot}. The simplest is perhaps to evaluate the Eulerian horizontal momentum equation as \cite{lighthill1992} did (his eq. 83) to obtain \eqref{Ue} (though some care must be taken with regard to the independent variables), however, the approach shown here is ultimately chosen to set up an explicit solution for the decay profiles pursued in Appendix \ref{sec:appc}.
\section{Explicit solutions for the Lagrangian drift}
\label{sec:appc}
As discussed in \S \ref{sec:stream}, the symbolic form \eqref{U2} provides a concise expression for the total Lagrangian drift. However, quantifying the streaming momentum requires us to compute the decay profiles explicitly. To do this, we define a complex function $f=y_1+i\zeta_1$ such that the linear vorticity equation \eqref{rels} becomes a fourth-order ordinary differential equation
\begin{equation}
    \label{code}
    \left(\frac{d^2}{db^2}-k^2\right)\left(\frac{d^2}{db^2}-k^2(1+iR)\right)f=0.
\end{equation}
Here, \eqref{code} yields a complete solution for the linear motion via $y_1=\text{Re}(f)$, $\zeta_1=\text{Im}(f)$, $x_1=-k^{-1}\text{Re}(f_b)$, and $\chi_1=k^{-1}\text{Im}(f_b)$. From the definition of $f$, it can be seen that $f=y_1+i\zeta_1$ describes the transverse oscillation amplitude at each $b$, and by incompressibility that $f_b=-kx_1+ik\chi_1$ describes the longitudinal oscillation amplitude. Without loss of generality, it is therefore convenient to express the boundary oscillations in terms of real-valued longitudinal and transverse amplitudes, as well as a phase shift $\phi$ between them
\begin{subeqnarray}
    x^{(1)}(a,b=0,\tau)=x_1(0)\sin\theta_1 + \chi_1(0)\cos\theta_1=A_l\sin(\theta_1+\phi), \\
    y^{(1)}(a,b=0,\tau)=y_1(0)\cos\theta_1+\zeta_1(0)\sin\theta_1=A_t\cos\theta_1,
\end{subeqnarray}
such that $f(0)=A_t$ and $f_b(0)=-A_lke^{-i\phi}$. Now, imposing a vanishing condition in the far-field, \eqref{code} has the following solution for $R>0$
\begin{equation}
    \label{code1}
    f(b)= A_t \frac{\lambda e^{kb}-e^{\lambda kb}}{\lambda - 1}+A_le^{-i\phi}\frac{e^{kb}-e^{\lambda kb}}{\lambda - 1},
\end{equation}
where $\lambda = \sqrt{1+iR}$. We may now calculate explicit solutions for the Lagrangian drift \eqref{U2}, which in terms of $f$ is given by
\begin{equation}
    \label{Uf}
    U(b)=\underbrace{\left(\frac{c}{4}|f|^2_{\,bb}\right)}_{U_S}+\underbrace{\left(-\frac{1}{2}ck^2R\int_{-\infty}^{b}\text{Im}\left(ff_{b'}^{*}\right)db'\right)}_{\left<u\right>},
\end{equation}
where $^*$ denotes a complex conjugate. Note that the Stokes momentum is given by
\begin{equation}
    \label{Usu}
    \int_{-\infty}^{0}U_S\,db=\frac{c}{2}\text{Re}\left[f_b(0)f^*(0)\right]=-\frac{1}{2}ckA_tA_l\cos\phi,
\end{equation}
as found in \eqref{flarea} by Stokes flow solution, here validated generally and independent of invoking \eqref{code}. It is also worth mentioning that the linear motion \eqref{code1} naturally follows a Helmholtz-style decomposition consisting of a potential and rotational term, whereas the Lagrangian drift cannot generally be decomposed as such due to interactions between these terms. 
\par From \eqref{code1} and \eqref{Uf}, the Lagrangian drift has the general structure
\begin{equation}
    \label{UU}  U(b)=ck^2\left[A_t^2F(b)+A_l^2G(b)+A_tA_l\left(H(b)\cos\phi + I(b)\sin\phi\right)\right],
\end{equation}
where each shape function may be further separated into Stokes and Eulerian components, reported in \S\ref{sec:shape} and presented in figure \ref{fig:tlp}. The resulting drift momentum is then given by
\begin{equation}
    \label{Mu}
    \mathcal{M}=\frac{ck}{8}\left[A_t^2\left(4-\frac{1}{r}-\frac{3}{r^2}\right)+A_l^2\left(\frac{3}{r}-\frac{3}{r^2}\right)+A_tA_l\left[\left(\frac{2}{r}-\frac{6}{r^2}\right)\cos\phi+\frac{4s}{r(r+1)}\sin\phi\right]\right].
\end{equation}
where $r=\sqrt{(\sqrt{1+R^2}+1)/2}$ and $s=\sqrt{(\sqrt{1+R^2}-1)/2}$ such that $\lambda = r+is$. Here, \eqref{Mu} is the generalization of \eqref{mtl}, which in the absence of streaming reduces to \eqref{Usu} as expected. This can be verified for both extremes: for Stokes flow, we have $r=1$ and $s=0$, whereas for inviscid flow, we can see from (\ref{qone}, \ref{rels}) that inviscid waves are necessarily irrotational at linear order, which requires $A_l=-A_t$ and $\phi=0$.
\par As a brief sanity check, we compare digestible versions of \eqref{UU} to known results. First, we consider irrotational waves $(A_l=-A_t, \phi = 0)$, where we find $F_E+G_E-H_E=0$ and $F_S+G_S-H_S=e^{2kb}$, yielding the classic result of \cite{stokes1847}. Next, we evaluate $U(0)$ 
\begin{equation}
    \label{U0}
    U(0)=\frac{ck^2}{4}\left[-\left(1+\frac{1}{r}\right)A_t^2+\left(3-\frac{1}{r}\right)A_l^2-2\left(1+\frac{1}{r}\right)A_tA_l\cos\phi\right].
\end{equation}
In the two limiting cases, we have
\begin{subeqnarray}
    U(0)= \frac{1}{2}ck^2\left[-A_t^2+A_l^2-2A_tA_l\cos\phi \right] \;\text{for}\; R=0, \\
    U(0)= \frac{1}{4}ck^2\left[-A_t^2+3A_l^2-2A_tA_l\cos\phi \right] \;\text{for}\; R\to\infty,
\end{subeqnarray}
where the $R=0$ case recovers \eqref{fl}, and the $R\to\infty$ case recovers the results of \cite{tuck1968}.
\subsection{Wall stress}
\label{sec:wall}
Next, we express the drift momentum in terms of the wall stress amplitude $\mathcal{T}_w$. Following \cite{weber1983}, the density-normalized tangential stress at linear order is
\begin{multline}
    \label{tinst}
    \nu\left(\dot{x}_b^{(1)}+\dot{y}_a^{(1)}\right)=\nu c\left[(y_1''+k^2y_1)\cos\theta_1 + (\zeta_1''+k^2\zeta_1)\sin\theta_1\right]\\
    =\text{Re}\left[\nu c(f_{bb}+k^2f)e^{-i\theta_1}\right].
\end{multline}
Hence, the oscillation amplitude of the tangential stress at the boundary is given by
\begin{equation}
    \label{tw}
    \mathcal{T}_w=\nu c\left[f_{bb}(0)+k^2f(0)\right].
\end{equation}
By substituting \eqref{code1} into \eqref{tw}, we obtain
\begin{equation}
    \label{altw}
    A_le^{-i\phi}=-A_t+\frac{1}{\lambda +1}\left(2A_t-\frac{\mathcal{T}_w}{\nu ck^2}\right),
\end{equation}
where it can be seen that setting $\mathcal{T}_w$ (complex) immediately fixes two of the geometric parameters (real) and vice versa. Assuming large $r$, it can be shown that applying \eqref{altw} to \eqref{Mu} recovers \eqref{Mstress}, and \eqref{Usu} is found as
\begin{equation}
    \label{Usu2}
    \int_{-\infty}^{0}U_S\,db=\frac{1}{2}ckA_t^2-\underbrace{\left(\frac{ckA_t^2}{2r}-\frac{A_tr}{2c}\left[\text{Re}(\mathcal{T}_w)+\left(1-\frac{1}{r}\right)\text{Im}(\mathcal{T}_w)\right]\right)}_{\mathcal{S}}+\mathcal{O}(r^{-2}),
\end{equation}
where we note that the Stokes and Eulerian streaming momentum are individually non-zero for $\mathcal{T}_w=0$, i.e. their cancellation is still important for a free surface. Moreover, it can be seen that setting $\mathcal{T}_w=0$ and applying \eqref{altw} to \eqref{U0} recovers
\begin{equation}
    U(0)=ck^2A_t^2\left(1-\frac{2}{r}\right)+\mathcal{O}(r^{-2}),
\end{equation}
identical to \cite{weber1983} and \cite{michele2025} for deep water (where $r\approx \sqrt{R/2}$). 
\par Finally, we note that $\mathcal{T}_w=0$ only guarantees that the waves are stress-free to linear order. At second order, there is a non-vanishing tangential stress via $U_b(0)\approx-2ck^3A_t^2$, meaning that infinitely deep waves require tangential forcing at second order to remain truly permanent, otherwise vorticity will begin to diffuse and the flow will no longer be steady. Thus, to justify our discussion in \S\ref{sec:stream} and \S\ref{sec:re} about surface wave packets (which are stress-free to all orders but not truly permanent due to viscous attenuation), we note that stress-free at second order can be satisfied by considering that freshly-generated waves induce a diffusing mean flow $V(b,\tau)$ such that $U_b(0,\tau)+V_b(0,\tau)=0$ (see \citealt{weber1983b}, \S 5). Since $V$ is at most second order in amplitude, it satisfies the linear diffusion equation $\dot{V}=\nu V_{bb}$, yielding
\begin{equation}
    \frac{\partial}{\partial \tau}\int_{-\infty}^{0}Vdb=-\nu U_b(0,\tau)=\mathcal{O}(r^{-2}),
\end{equation}
which is negligible for times shorter than $1/\nu k^2$. In contrast, the linear stress terms in \eqref{Mstress} are $\mathcal{O}(r^{-1})$, hence the leading-order streaming momentum still vanishes for a free surface.
\subsection{Shape functions}
\label{sec:shape}
The Stokes shape functions corresponding to \eqref{UU} are given by
\begin{equation*}
    F_S(b)=\gamma\bigg[(r^2+s^2)e^{2kb}+r^2e^{2rkb}+(r+1)e^{(r+1)kb}\left(s(r-1)\sin(skb)-(r+s^2)\cos(skb)\right)\bigg],
\end{equation*}
\begin{equation*}
    G_S(b)=\gamma\bigg[e^{2kb}+r^2e^{2rkb}+(r+1)e^{(r+1)kb}\left(s\sin(skb)-\cos(skb)\right)\bigg],
\end{equation*}
\begin{equation*}
    H_S(b)=\gamma\bigg[2re^{2kb}+2r^2e^{2rkb}+(r+1)e^{(r+1)kb}\left(rs\sin(skb)-(r+1+s^2)\cos(skb)\right)\bigg],
\end{equation*}
\begin{equation*}
    I_S(b)=\gamma\bigg[-2se^{2kb}-(r+1)e^{(r+1)kb}\left((r-1+s^2)\sin(skb)-s(2-r)\cos(skb)\right)\bigg].
\end{equation*}
And the Eulerian shape functions are given by
\begin{equation*}   
    F_E(b)= \gamma\left[\frac{s^2}{2}e^{2rkb}-(r-1)e^{(1+r)kb}\left(s(r+1)\sin(skb)+(r-s^2)\cos(skb)\right)\right],
\end{equation*}
\begin{equation*}   
    G_E(b)= \gamma\left[\frac{s^2}{2}e^{2rkb}-(r-1)e^{(1+r)kb}\left(s\sin(skb)+\cos(skb)\right)\right],
\end{equation*}
\begin{equation*}   
    H_E(b)= \gamma\left[s^2e^{2rkb}-(r-1)e^{(1+r)kb}\left(s(r+2)\sin(skb)+(r+1-s^2)\cos(skb)\right)\right],
\end{equation*}
\begin{equation*}   
    I_E(b)= \gamma\left[(r-1)e^{(1+r)kb}\left((s^2-r+1)\sin(skb)+rs\cos(skb)\right)\right],
\end{equation*}
where we have defined $\gamma = 1/[(r-1)^2+s^2]$. Note that $\gamma (r^2+s^2)=1+(2r-1)/2r(r-1)$ via partial fractions, meaning $F_S$ has a viscosity-independent term for all $R$.

\bibliographystyle{jfm}
\bibliography{jfm}
\end{document}